\documentclass[lettersize,journal]{IEEEtran}
\usepackage{amsmath,amsfonts}
\usepackage{algorithmic}
\usepackage{algorithm}
\usepackage{array}
\usepackage{amssymb}
\usepackage{subfigure}
\usepackage{textcomp}
\usepackage{stfloats}
\usepackage{url}
\usepackage{verbatim}
\usepackage{graphicx}
\usepackage{cite}
\usepackage{amsthm}
\newtheorem{theorem}{Theorem}
\newtheorem{lemma}{Lemma}

\newtheorem{corollary}{Corollary}
\newtheorem{example}{Example}
\usepackage[normalem]{ulem}
\usepackage{threeparttable}
\usepackage{makecell}
\begin{document}

\title{Downlink Massive Random Access: Coding Overhead within $1 + \log_2 e$ Bits or Even Completely Eliminated}

% \author{
% \IEEEauthorblockN{Yuchen Liao and Wenyi Zhang}
% \IEEEauthorblockA{\textit{Department of Electronic Engineering and Information Science} \\
% \textit{University of Science and Technology of China}\\
% \textit{Hefei, China}\\
% Email: wenyizha@ustc.edu.cn}
% }

\author{Yuchen Liao, Wenyi Zhang
\thanks{An earlier version of this paper was presented in part at the 2026 IEEE International Symposium on Information Theory (ISIT)~\cite{liao2026isit}.}
\thanks{Y. Liao and W. Zhang are with Department of Electronic Engineering and Information Science, University of Science and Technology of China, Hefei, China (wenyizha@ustc.edu.cn).}}

\maketitle

\begin{abstract}
In downlink massive random access (DMRA), a base station transmits messages to $k$ active users randomly selected from a population of $n$ potential users, with messages drawn from a $q$-ary alphabet. Each active user does not know which other users are active. Enumerating the active users requires approximately $k\log_2 n$ bits of overhead for coding, a significant cost as $n$ grows large. A recent random coding argument suggests that this overhead can be bounded regardless of $n$. We formulate DMRA code design as a covering array problem and study its overhead bound as well as explicit construction. Via a greedy row-by-row construction of covering arrays, it is established that the DMRA coding overhead is within $1 + \log_2 e$ bits beyond the net payload $k \log_2 q$ bits. Furthermore, via bundling multiple consecutive messages to create an extended alphabet of size no smaller than the user population size $n$, an algebraic code construction based on orthogonal arrays is proposed, that completely eliminates the coding overhead. Encoding is accomplished by Lagrange interpolation, and decoding by polynomial evaluation, both incurring complexity independent of $n$.
\end{abstract}


\section{Introduction}\label{sec:intro}

Consider a downlink massive random access (DMRA) scenario where a transmitter (a.k.a. base station) wishes to transmit common messages to $k$ active receivers (a.k.a. users) selected at random from a total of $n$ potential users, typically with $k \ll n$. The base station knows who are active and what message each active user should receive. Each active user, however, knows only that it is active and is aware of its own identity; it does not know who the other $k-1$ active users are. This information asymmetry creates an addressing problem: each active user must be able to identify which part of the transmitted message is intended for it.

A naive solution appends the identities of all $k$ active users to the transmitted message, incurring an overhead of approximately $k\log_2 n$ bits. In massive machine-type communication (mMTC) systems\cite{chen20jsac}, where a base station may serve up to one million devices per square kilometer, this overhead easily far exceeds the payload, rendering such an approach highly inefficient.

Is such an overhead fundamentally necessary? In a recent work \cite{song25tit}, Song, Attiah and Yu showed via a random coding argument that the overhead can be reduced to within some upper bound irrespective of the number of potential users. The core idea is best illustrated by a simple special case. Suppose the $k$ active users are drawn uniformly from all $\binom{n}{k}$ possible combinations, and active users messages are independent and identically distributed (i.i.d.) uniform bit. Generate a codebook as a sequence of length-$n$ binary vectors, indexed as $1, 2, \ldots$. Given $k$ active users and their associated messages, search sequentially among the vectors in the codebook until finding a vector whose elements at positions corresponding to the $k$ active users exactly match these $k$ active users' messages. Finally, use a variable-length uniquely decodable lossless code (e.g., Shannon code) to encode the index of the found vector. For example, with codebook $\{0000, 1111, 0101, 1010, 1100, \ldots\}$, when users $1$ and $3$ are active with messages $1$ and $0$ respectively, one only needs to search for a vector of pattern 1X0X, where X denotes a ``don't-care'' position that can be any symbol in the message alphabet, and the first such vector is $1100$ with index $5$. Consider the ensemble performance averaged over randomly generated codebooks, in which the vectors are mutually independent, each consisting of $n$ i.i.d. Bernoulli$(1/2)$ bits. Therefore, for given $k$ active users and their associated messages, each vector in the random codebook matches them with probability $2^{-k}$, and the first matched index is a geometric random variable with mean $2^k$. Such a geometric random variable has an entropy slightly larger than $k$ bits, thereby corresponding to a variable-length lossless code of rate independent of $n$.

In this paper, we adopt a deterministic coding approach, focusing on how we can develop a coding scheme that realizes the performance promised by the random coding argument. We point out that the DMRA model is intimately connected with a classical topic in combinatorics known as covering arrays. Viewing a codebook as a sequence of length-$n$ vectors over the message alphabet, we need to guarantee that an arbitrary combination of active users and their associated messages can be matched by at least one vector in the codebook. This is precisely the defining property of a covering array, denoted by $\mathrm{CA}(M; n, k, q)$, i.e., an $M \times n$ array over a $q$-ary alphabet such that every $k$-subset of columns contains every $q^k$ possible message combinations in at least one row.

For example, consider the case $n = 3$, $k = 2$, and $q = 3$ shown in Table~\ref{tab:concise_codebook_en}. When users 1 and 3 are active with messages 1 and 1 respectively, the corresponding pattern is represented by the vector 1X1. The first row in the covering array that matches this pattern is 101, whose index is 4. The encoder thus outputs this index. Upon receiving this index, user 1 reads the first entry (which is 1), and user 3 reads the third entry (which is 1). For each row of this covering array, the number of patterns that are first covered by this row determines the probability distribution of the encoder output, as

\(
\{1/9, 1/9, 1/9, 1/9, 1/9, 1/9, 1/9, 2/27, 2/27, 2/27\},
\)

\noindent whose entropy can be calculated as $3.3$ bits, and whose Huffman code achieves an expected length of $3.33$ bits. These are fairly close to the net payload of $2\log_2 3 \approx 3.17$ bits. In contrast, explicitly encoding the identities of two active users would require $2 \log_2 3$ overhead bits, together with the net payload, leading to a total of $4\log_2 3 \approx 6.34$ bits,\footnote{If the constraint of integer-valued codeword length is considered, the situation will be even worse.} --- significantly higher than $3.33$ bits. As will be shown in Section \ref{sec:greedy}, for any $(n, k, q)$, a greedy construction of covering array as codebook ensures that the overhead beyond the net payload $k \log_2 q$ is less than $\log_2 e + 1 \approx 2.44$ bits, regardless of $n$.

\begin{table}[htbp]
    \vspace{-0.7em}
    \centering
    \caption{Example of $\mathrm{CA}(10; 3, 2, 3)$ as DMRA codebook}
    % \vspace{-0.5em}
    \label{tab:concise_codebook_en}
    \begin{tabular}{|c|c|c|}
        \hline
        \textbf{Index} & \textbf{Vector} & \textbf{Patterns first covered by this row} \\ 
        \hline
        1  & $(0,0,0)$ & 00X,\ 0X0,\ X00 \\
        \hline
        2  & $(0,1,1)$ & 01X,\ 0X1,\ X11 \\
        \hline
        3  & $(0,2,2)$ & 02X,\ 0X2,\ X22 \\
        \hline
        4  & $(1,0,1)$ & 10X,\ 1X1,\ X01 \\
        \hline
        5  & $(1,1,0)$ & 11X,\ 1X0,\ X10 \\
        \hline
        6  & $(2,0,2)$ & 20X,\ 2X2,\ X02 \\
        \hline
        7  & $(2,2,0)$ & 22X,\ 2X0,\ X20 \\
        \hline
        8  & $(1,1,2)$ & 1X2,\ X12 \\
        \hline
        9  & $(1,2,1)$ & 12X,\ X21 \\
        \hline
        10 & $(2,1,1)$ & 21X,\ 2X1 \\
        \hline
    \end{tabular}
    \vspace{-0.7em}
\end{table}

Can this overhead be further reduced, possibly to zero? The key is to construct a special covering array in which every pattern is covered by exactly one row. This is called an orthogonal array of index unity, denoted by \(\mathrm{OA}(M;n,k,q)\). Revisiting the earlier example with \(n=3\), \(k=2\), and \(q=3\), such an array is displayed in Table \ref{tab:oa_codebook_en}. Each row covers exactly \(\binom{3}{2}=3\) patterns, and the resulting array has \(3^2=9\) rows. Since every pattern corresponds to a distinct row, the index is uniformly distributed, with entropy equal to the net payload \(2\log_2 3\). Thus, the construction achieves the information-theoretic lower bound on the coding rate.

\begin{table}[htbp]
    \vspace{-0.7em}
    \centering
    \caption{Example of $\mathrm{OA}(9; 3, 2, 3)$ as DMRA codebook}
    % \vspace{-0.5em}
    \label{tab:oa_codebook_en}
    \begin{tabular}{|c|c|c|}
        \hline
        \textbf{Index} & \textbf{Vector} & \textbf{Patterns first covered by this row} \\ 
        \hline
        1 & $(0,0,0)$ & 00X 0X0 X00 \\ 
        \hline
        2 & $(1,1,1)$ & 11X 1X1 X11 \\ 
        \hline
        3 & $(2,2,2)$ & 22X 2X2 X22 \\ 
        \hline
        4 & $(0,1,2)$ & 01X 0X2 X12 \\ 
        \hline
        5 & $(1,2,0)$ & 12X 1X0 X20 \\ 
        \hline
        6 & $(2,0,1)$ & 20X 2X1 X01 \\ 
        \hline
        7 & $(0,2,1)$ & 02X 0X1 X21 \\ 
        \hline
        8 & $(1,0,2)$ & 10X 1X2 X02 \\ 
        \hline
        9 & $(2,1,0)$ & 21X 2X0 X10 \\ 
        \hline
    \end{tabular}
    \vspace{-0.7em}
\end{table}

A classical construction of orthogonal arrays of index unity is due to Bush \cite{bush1952orthogonal}. It uses polynomial evaluation over a finite field whose size is required to be a prime power and no smaller than $n$, so that distinct field elements can be assigned to the users. In our DMRA model, this requirement can be satisfied by bundling \(r = \left\lceil \log_{q} n \right\rceil\) consecutive messages together so that $q^r \geq n$. Encoding and decoding are performed through polynomial interpolation and evaluation, respectively, without explicitly storing the codebook. As will be shown in Section \ref{sec:algebraic}, for any $(n, k, q)$, such an algebraic construction of DMRA code achieves zero coding overhead.

The remainder of the paper is organized as follows. Section \ref{sec:rel} reviews related work on massive access and necessary preliminaries on covering and orthogonal arrays. Section \ref{sec:model} formalizes the DMRA coding problem and establishes the entropy lower bound. Section \ref{sec:greedy} presents the greedy coding scheme and establishes the general overhead bound. Section \ref{sec:algebraic} develops the algebraic coding scheme based on field extension and orthogonal array construction. Section \ref{sec:complexity} analyzes the complexity and implementation aspects of both schemes, and Section \ref{sec:conclusion} concludes the paper.

\section{Background}\label{sec:rel}

This section reviews the literature from two key domains underpinning our work: massive access in wireless communication, and the combinatorial theory of covering and orthogonal arrays.

\subsection{Massive Access}

Massive access is a key scenario in 5G and beyond wireless communication, supporting a large number of devices with sporadic traffic \cite{chen20jsac}. Existing research has focused primarily on uplink massive access, including active user identification in many-access channels \cite{chen17tit, robin21isit, ravi21tit} and unsourced random access \cite{polyanskiy17isit, fengler19arxiv1, gao22tit}. In these settings, the base station must identify active users and decode their messages from a superposition of transmitted signals. The downlink problem considered here is different: the base station knows the active user set, but must convey individual messages so that each user can retrieve its own message using only its local activation status.

Downlink massive access has received comparatively less attention \cite{song25tit,guo14isit,kang21tit,song22isit,kalor22tc}. An early work \cite{guo14isit} studied the degraded many-broadcast channel and established a message-length capacity notion for the many-user regime. In the presence of feedback, \cite{kang21tit} considered the minimum feedback required for collision-free scheduling, while \cite{kalor22tc} investigated joint encoding of acknowledgment bits in the massive access setting. Most relevant to our work, [2] proposed the DMRA model and studied it based on a random coding argument. We adopt this model and develop deterministic coding constructions based on covering arrays.

\subsection{Covering and Orthogonal Arrays}

Covering arrays are well-established combinatorial objects, with prominent applications in software and hardware testing \cite{sloane93jcd,colbourn04lm,torres13iss,lawrence11tejoc}. A central problem is to determine the minimum number of rows \(M(n,k,q)\) required for a covering array with parameters \((n,k,q)\). Exact values are known only for a few special cases \cite{katona, kleitman_and_spencer}, while extensive work has established upper bounds and asymptotic results for various parameter regimes \cite{torres12ins, torres18dcc, torres17optl, torres18mpe, colbourn25online, gargano93gac, bounds_u, sarkar17siam, francetic17jcd}. A range of construction algorithms is also available; see \cite{torres19access} and references therein. Of particular relevance here are the row-by-row greedy constructions \cite{cohen97aetg,bryce07density}, which apply to arbitrary parameters and form the basis of the deterministic coding scheme developed in Section \ref{sec:greedy}.

An orthogonal array \(\mathrm{OA}(M;n,k,q,\lambda)\) is a covering array with the additional property that every \(k\)-column symbol combination occurs in exactly \(\lambda\) distinct rows. Consequently, \(M=\lambda q^k\). Since any covering array requires at least \(q^k\) rows, an orthogonal array with index unity \(\lambda=1\), denoted by \(\mathrm{OA}(q^k;n,k,q)\), is a minimum covering array in which every pattern occurs exactly once. This uniform coverage is particularly useful for DMRA coding, as it yields a uniform distribution over the row indices and hence permits zero coding overhead. A classical construction of orthogonal arrays of index unity is due to Bush \cite{bush1952orthogonal}, which will provide the basis for the algebraic coding scheme developed in Section \ref{sec:algebraic}.

\section{Problem Formulation}\label{sec:model}

In this section, we formalize the DMRA coding problem as a lossless source coding problem. We focus on the efficient representation of the identities and messages of active users. The effects of noisy channels are not considered, as in practice channel coding can be applied additionally to encapsulate and hence protect the lossless source codewords.

\subsection{Source Model}\label{subsec:source-model}

Recall that $n$ denotes the total number of potential users, $k$ the number of active users, and $q$ the alphabet size. The activation vector $\underline{S}\in\{0,1\}^n$ indicates the activation status of users:
\begin{equation}
S_i =
\begin{cases}
1, & \text{if user } i \text{ is active},\\
0, & \text{if user } i \text{ is inactive},
\end{cases}
\label{eq:S}
\end{equation}
satisfying $\sum_{i=1}^n S_i = k$. The active user set is assumed to be uniformly distributed over all $\binom{n}{k}$ subsets of users.

A message vector $\underline{W}\in\{0,1,\ldots,q-1,\phi\}^n$ contains the messages intended for the users at the corresponding indices:
\begin{equation}
W_i =
\begin{cases}
\text{uniform over } \{0,1,\ldots,q-1\}, & \text{if } S_i = 1,\\
\phi, & \text{if } S_i = 0.
\end{cases}
\label{eq:W}
\end{equation}
where $\phi$ denotes the void symbol, indicating that no message is intended for an inactive user. The message for each active user is assumed to be uniformly distributed over the message alphabet, and messages of distinct active users are mutually independent.

The activation vector $\underline{S}$ and the message vector $\underline{W}$ together specify the source model. Each realized pair $(\underline{s},\underline{w})$ of them is called a \emph{pattern}, as introduced in Section \ref{sec:intro}. Let $\mathcal{P}$ denote the set of all distinct patterns. The size of $\mathcal{P}$ is $\binom{n}{k} q^k$: there are $\binom{n}{k}$ ways to choose which users are active, and for each such choice, $q^k$ possible message assignments.

\subsection{Lossless Source Coding}

A lossless source code for DMRA is a representation of $\mathcal{P}$ by a set of possibly variable-length binary codewords, apriori known to the base station (encoder) and all users (decoders).

\paragraph{Encoding}
For every pattern $(\underline{s}, \underline{w}) \in \mathcal{P}$, the encoder is a mapping
\begin{equation}
    (\underline{s}, \underline{w}) \mapsto c(\underline{s}, \underline{w}) \in \{0, 1\}^\ast,
\end{equation}
where $\{0, 1\}^\ast$ denotes the set of finite-length binary sequences.

Specifically, we consider encoders consisting of two stages. The first stage involves covering arrays, as exemplified in Section \ref{sec:intro}. Given a covering array $\mathrm{CA}(M; n, k, q)$, this stage determines an index $1 \leq g(\underline{s}, \underline{w}) \leq M$ for every pattern $(\underline{s}, \underline{w}) \in \mathcal{P}$, which corresponds to the first row in $\mathrm{CA}(M; n, k, q)$ that covers $(\underline{s}, \underline{w})$, i.e., its element in the $i$-th position with $s_i = 1$ coinciding with $w_i$, for $i = 1, \ldots, n$. The second stage is a uniquely decodable lossless code that maps the index $g(\underline{s}, \underline{w})$ to a binary codeword.

the overall encoder mapping is hence the composition
\begin{equation}
(\underline{s}, \underline{w}) \mapsto g(\underline{s}, \underline{w}) \mapsto c(\underline{s}, \underline{w}).
\end{equation}
There are exactly $M$ possible codewords, which can also be collectively written as
\begin{equation}
\mathcal{C} = (c(1), c(2), \ldots, c(M)),
\end{equation}
where the indices correspond to the rows of $\mathrm{CA}(M; n, k, q)$. We denote the length of $c(m)$ by $\ell(m)$.

A key point here is that the indexing $g$ need not be injective; for a covering array, several different patterns may be indexed by the same row.

\paragraph{Decoding}
In DMRA, each user $i$ knows its own activation status $s_i$. We write the decoder mapping for user $i$ formally as
\begin{equation}
\hat{w}_i = f_i(c(\underline{s}, \underline{w}), s_i),
\end{equation}
satisfying if $s_i = 0$, $\hat{w}_i = \phi$, and if $s_i = 1$, $\hat{w}_i = w_i$, for $i = 1, \ldots, n$.

The decoding procedure is simple for the two-stage encoding considered. Given a received binary codeword $c(\underline{s}, \underline{w})$, an active user $i$ first recovers the index $g(\underline{s}, \underline{w})$, and then retrieves its intended message $w_i$ from the covering array by reading the $i$-th entry of the $g(\underline{s}, \underline{w})$-th row. Inactive users certainly do not engage in decoding.

\subsection{Performance Measure}

The random source pattern $(\underline{S}, \underline{W})$ induces a probability distribution on the index $g(\underline{S}, \underline{W})$ over $\{1,\ldots,M\}$. The coding efficiency can therefore be measured by the expected codeword length:
\begin{equation}
\bar{\ell} = \mathbb{E}[\ell(g(\underline{S}, \underline{W}))],
\end{equation}
which is solely determined by the covering array used; --- the covering array influences the probability distribution of $g(\underline{S}, \underline{W})$, which can then be compressed by the Huffman algorithm to minimize the expected codeword length.

In order to benchmark the behavior of $\bar{\ell}$, let us do the following calculation. The entropy of the source pattern $(\underline{S}, \underline{W})$ is
\begin{equation}
H(\underline{S},\underline{W}) = H(\underline{S}) + H(\underline{W}|\underline{S})
= \log_2\binom{n}{k} + k\log_2 q.
\end{equation}
The term $H(\underline{S}) = \log_2\binom{n}{k} \approx k \log_2 n$ corresponds to the cost of specifying the active user set. Then, suppose that each user knows $\underline{S}$, which thus serves as the side information for both encoding and decoding. The conditional entropy
\begin{equation}
H(\underline{W}|\underline{S}) = k\log_2 q
\end{equation}
is the ultimate limit of $\bar{\ell}$ under that ideal circumstance. In DMRA, however, each user $i$ only possesses the local side information $S_i$ regarding its own activity status. Therefore the challenge of coding is to exploit such local side information so as to approach $k \log_2 q$. We thus define the overhead of coding by the gap $\bar{\ell} - \bar{\ell}_{\underline{W}|\underline{S}}$, where $\bar{\ell}_{\underline{W}|\underline{S}}$ denotes the expected codeword length of the binary Huffman code for a uniform distribution over $\{1, \ldots, q^k\}$. It is desirable to make this gap independent of $n$, and as small as possible. Note that we use $\bar{\ell}_{\underline{W}|\underline{S}}$ as the benchmark because it accounts for the integer constraint on binary codeword lengths, unlike the entropy \(k\log_2 q\), which serves only as an information-theoretic lower bound.

\section{General Bound via Greedy Construction}\label{sec:greedy}

This section shows that via greedily constructing the covering array in DMRA coding, the overhead can be upper bounded within $1 + \log_2 e \approx 2.44$ bits, for any $(n, k, q)$-tuple. We have the following theorem.

\begin{theorem}\label{thm:main}
    For any $(n, k, q)$, $k \leq n$, $q \geq 2$, there exist deterministic DMRA codes such that the expected codeword length satisfies:
    \begin{equation}\label{var.bound}
        \bar{\ell} < k \log_2 q + \log_2 e + 1.
    \end{equation}
\end{theorem}

Before proving Theorem \ref{thm:main}, we first discuss the upper bound in (\ref{var.bound}). In the proof, we will show that, under a greedy construction of $\mathrm{CA}(M; n, k, q)$, the probability distribution of the index $g(\underline{S}, \underline{W})$ is dominated by a geometric distribution with parameter $q_{-k}$, whose entropy is upper bounded by $k \log_2 q + \log_2 e$, corresponding to the first two terms in the right side of (\ref{var.bound}). The additional $1$ bit in the third term therein is due to the integer constraint in the stage of lossless coding.

\begin{figure}[htb]
\centering
\subfigure[$k=2$]{
   \includegraphics[width=0.47\textwidth]{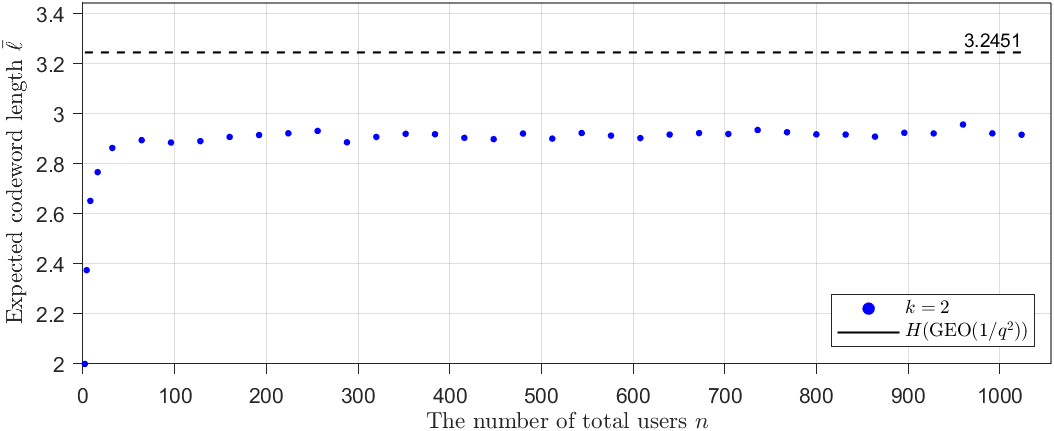}
}\\
\subfigure[$k=3$]{
   \includegraphics[width=0.47\textwidth]{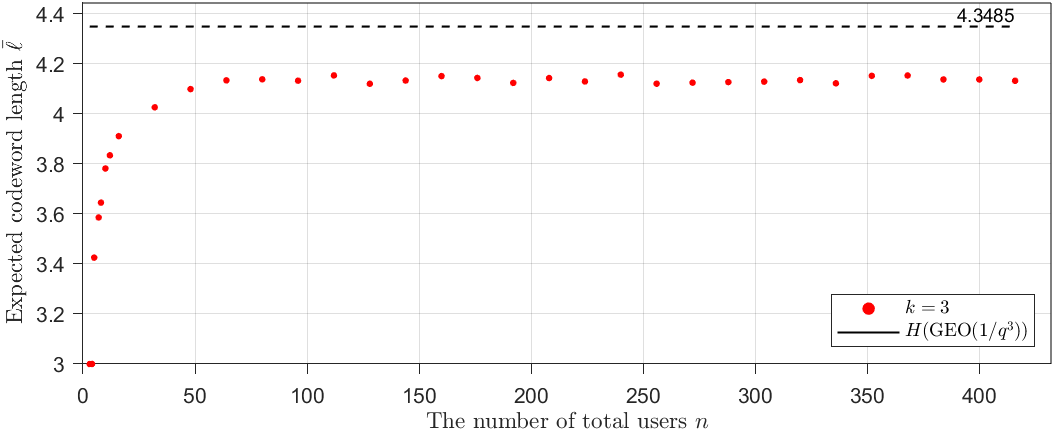}
}
\caption{Expected codeword length $\bar{\ell}$ versus total number of users $n$ for $q=2$. The slight fluctuations of $\bar{\ell}$ with $n$ are due to Huffman coding, used in the second stage of the encoding procedure.}
\label{fig:greedy}
\end{figure}

For illustration we conduct numerical experiments for $k = 2, 3$ and $q = 2$, and plot the resulting expected codeword length $\bar{\ell}$ versus $n$ in Figure~\ref{fig:greedy}.\footnote{For implementation efficiency, here the covering arrays are generated by the density algorithm\cite{bryce07density} which is an approximation of the greedy algorithm.} We observe that $\bar{\ell}$ remains steady as $n$ grows large, and that it can be even smaller than $H(\mathrm{GEO}(q^{-k}))$, suggesting that the probability distribution of the index $g(\underline{S}, \underline{W})$ in the first stage of encoding actually decreases much faster than the geometric distribution $\mathrm{GEO}(q^{-k})$.

Now let us prove Theorem \ref{thm:main}.
\begin{proof}
    Let us recall the two-stage encoding procedure described in the previous section. For a given covering array $\mathsf{CA}(M; n, k, q)$, the encoder finds the first row therein that covers the given pattern $(\underline{S}, \underline{W})$ for encoding, and then compress the found row index $g(\underline{S}, \underline{W})$ using a uniquely decodable lossless code.
    
    For constructing the covering array $\mathsf{CA}(M; n, k, q)$, we adopt a greedy strategy \cite{cohen97aetg} \cite{bryce07density}. Initially, an empty array covers no pattern, and the number of uncovered patterns is initialized as $U_0 = |\mathcal{P}| = \binom{n}{k} \cdot q^k$. To begin, we add a vector from $\mathcal{Q}^n = \{0, \ldots, q - 1\}^n$ as the first row in $\mathsf{CA}(M; n, k, q)$, denoted as $\mathsf{CA}_1$ for short. Any vector in $\mathcal{Q}^n$ covers $\binom{n}{k}$ patterns in $U_0$, and is hence arbitrarily chosen. Therefore the number of uncovered patterns after adding $\mathsf{CA}_1$ becomes
    \begin{equation}
        U_1 = U_0 - \binom{n}{k} = U_0 (1 - q^{-k}).
    \end{equation}
    We iteratively add new (i.e., not appearing in the covering array yet) vectors in $\mathcal{Q}^n$ to $\mathsf{CA}(M; n, k, q)$, in a greedy fashion that each newly added vector covers as many previously uncovered patterns as possible. That is, if the covering array already contains $\{\mathsf{CA}_1, \ldots, \mathsf{CA}_m\}$, then we choose $\mathsf{CA}_{m + 1}$ as the one in $\mathcal{Q}^n \setminus \{\mathsf{CA}_1, \ldots, \mathsf{CA}_m\}$ that covers the largest number of patterns uncovered by any of $\{\mathsf{CA}_1, \ldots, \mathsf{CA}_m\}$. The construction is completed when every pattern in $\mathcal{P}$ has been covered by at least one of $\{\mathsf{CA}_1, \ldots, \mathsf{CA}_M\}$, and these $M$ rows constitute the covering array $\mathsf{CA}(M; n, k, q)$.

    As implied by the analysis in \cite{cohen97aetg} \cite{bryce07density}, there exists a super-geometric decay trend along
    \begin{equation*}
    U_0 = \binom{n}{k} q^k, U_1, U_2, \ldots, U_{M - 1}, U_M = 0,
    \end{equation*}
    the numbers of uncovered patterns in consecutive additions of rows to $\mathsf{CA}(M; n, k, q)$. It is given as follows:
    \begin{equation}
        U_{m+1} \leq U_m-\frac{U_m}{q^k} = U_m(1-q^{-k}), \quad m = 0, 1, \ldots\label{recursion}
    \end{equation}

    At this point, let us use (\ref{recursion}) to complete the proof of Theorem \ref{thm:main}, and for the sake of completeness, provide a proof of (\ref{recursion}) after that.

    Since the pattern $(\uline{S}, \uline{W})$ is uniformly distributed according to the source model in Section \ref{sec:model}, evaluating the probability distribution of the index $g(\uline{S}, \uline{W})$ reduces into simple counting:
    \begin{equation}
        P(m) = \mathrm{Pr}\{g(\uline{S}, \uline{W}) = m\} = \frac{U_{m - 1} - U_m}{U_0}, \quad m = 1, 2, \ldots
    \end{equation}

    Therefore, we can bound the expectation of $g(\uline{S}, \uline{W})$:
    \begin{align}
        \mathbb{E}[g(\uline{S}, \uline{W})] 
        &= \sum_m P(m) m \nonumber\\
        &= \frac{1}{U_0} \sum_m (U_{m - 1} - U_m) m \nonumber\\
        &= \frac{1}{U_0} \sum_m U_m \nonumber\\
        &\leq \frac{1}{U_0} \sum_m U_0 (1 - q^{-k})^m = q^k,
    \end{align}
    where the inequality is from recursively applying (\ref{recursion}).

    For probability distributions supported over positive integers with a given expectation, geometric distribution achieves the maximum entropy. Therefore, we have
    \begin{align}
        H(g(\uline{S}, \uline{W})) &\leq H(\mathrm{GEO}(1/\mathbb{E}[g(\uline{S}, \uline{W})])) \nonumber\\
        &\leq H(\mathrm{GEO}(q^{-k})) \nonumber\\
        &= k \log_2 q - (q^k - 1) \log_2 (1 - q^{-k}) \nonumber\\
        &\leq k \log_2 q + \log_2 e,
    \end{align}
    where we have used the fact that the entropy of geometric distribution is monotonically increasing with its expectation.
    
    When applying a uniquely decodable lossless code to compress $g(\uline{S}, \uline{W})$, due to the integer constraint on codeword lengths, the expected codeword length satisfies
    \begin{align}
        \bar{\ell} &= \mathbb{E}[\ell(g(\uline{S}, \uline{W}))] \nonumber\\
        &< H(g(\uline{S}, \uline{W})) + 1 \nonumber\\
        &\leq k \log_2 q + \log_2 e + 1,
    \end{align}
    establishing (\ref{var.bound}), which can be guaranteed by the Shannon code, for example.

    Now let us provide a proof of (\ref{recursion}), whose idea essentially follows that in \cite[Sec. 3]{cohen97aetg}. Define the set:
    \begin{equation}
        \mathcal{U} = \left\{(v, p): v \in \mathcal{Q}^n, p \text{ is covered by } v \right\};
    \end{equation}
    that is, the collection of all possible vectors and all the patterns covered correspondingly.

    Suppose that $\mathsf{CA}_1, \ldots, \mathsf{CA}_m$ have been added to the covering array already. Define the set:
    \begin{align}
        \mathcal{U}^\prime &= \left\{(v, p): v \in \mathcal{Q}^n \setminus \{\mathsf{CA}_1, \ldots, \mathsf{CA}_m\}, \right. \nonumber\\
        & p \text{ is covered by } v \text{ but not covered by any of } \nonumber\\
        & \left. \{\mathsf{CA}_1, \ldots, \mathsf{CA}_m\} \right\};
    \end{align}
    that is, the subset of $\mathcal{U}$ that have not been covered by $\mathsf{CA}_1, \ldots, \mathsf{CA}_m$.

    Then we calculate the cardinality of $\mathcal{U}^\prime$ in two ways:
    \begin{itemize}
        \item For any $v \in \mathcal{Q}^n$, denote by $U(v)$ the number of patterns that have not been covered by $\mathsf{CA}_1, \ldots, \mathsf{CA}_m$, but can be covered by $v$. According to the definition of $\mathcal{U}^\prime$, we have
        \begin{equation}\label{eqn:Uprime1}
            |\mathcal{U}^\prime| = \sum_{v \in \mathcal{Q}^n} U(v).
        \end{equation}
        Note that for $v \in \{\mathsf{CA}_1, \ldots, \mathsf{CA}_m\}$ we clearly have $U(v) = 0$, thereby playing no role in the calculation of (\ref{eqn:Uprime1}).
        \item For any pattern $p$, there are exactly $q^{n - k}$ vectors in $\mathcal{Q}^n$ that cover it because only $k$ positions in a covering vector are specified by $p$ and the remaining $n - k$ positions can be arbitrarily chosen. For any $(v, p) \in \mathcal{U}^\prime$, all the $q^{n - k}$ covering vectors for $p$ should be contained in $\mathcal{U}^\prime$, because otherwise there will be some $\tilde{v} \in \{\mathsf{CA}_1, \ldots, \mathsf{CA}_m\}$ covering $p$, in contradiction with the definition of $\mathcal{U}^\prime$. Furthermore, the total number of different patterns occurring in $\mathcal{U}^\prime$ is exactly $U_m$. Therefore we have
        \begin{equation}\label{eqn:Uprime2}
            |\mathcal{U}^\prime| = q^{n - k} U_m.
        \end{equation}
    \end{itemize}

    Comparing (\ref{eqn:Uprime1}) and (\ref{eqn:Uprime2}) leads to
    \begin{align}\label{eqn:Uprime1vs2}
        q^{n - k} U_m = \sum_{v \in \mathcal{Q}^n} U(v) \leq q^n \max_v U(v).
    \end{align}

    The greedy construction identifies the vector $v$ that attains $\max_v U(v)$ as $\mathsf{CA}_{m + 1}$ in the covering array (ties broken arbitrarily). This way, $\max_v U(v)$ is nothing but $U_m - U_{m + 1}$, and consequently (\ref{eqn:Uprime1vs2}) becomes
    \begin{align}
        q^{n - k} U_m &\leq q^n (U_m - U_{m + 1}) \nonumber\\
        q^{-k} U_m &\leq U_m - U_{m + 1},
    \end{align}
    which is exactly (\ref{recursion}).
\end{proof}

An interesting observation from the proof is that the number of rows $M$ in $\mathrm{CA}(M; n, k, q)$ is on the order of $\log n$. Since the greedy construction yields $U_m \leq U_0 (1 - q^{-k})^m$ (starting with $U_{0} = \binom{n}{k}q^{k}$), and $U_m$ is always an integer, as soon as $U_0 (1 - q^{-k})^m < 1$ for some $m$, we must have $U_m = 0$ and therefore can terminate the construction of the covering array. This leads to $M = O(kq^{k}\log n)$.

\section{Zero Gap with Message Extension} \label{sec:algebraic}

The greedy construction in the previous section provides a deterministic approach to DMRA coding with a modest overhead no greater than $2.44$ bits. But it still suffers from several drawbacks. First, the row-by-row greedy construction of covering arrays incurs excessive complexity in terms of construction, storage, and indexing. Second, the variable-length coding in the second stage of encoding incurs extra processing. In this section, for the scenario where it is possible to bundle together multiple messages to create a sufficiently large alphabet with size no smaller than the number of potential users, we propose an algebraic construction, which addresses the preceding issues, and furthermore completely eliminate the overhead of coding.

We first treat the basic case where the message alphabet size is a prime number, and then extend the construction to arbitrary alphabet sizes via a mixed-radix representation.

\subsection{Prime Message Alphabet Size}

For the greedy construction in the previous section, the overhead stems from the redundancy in the covered patterns among rows; that is, a pattern may be covered by multiple rows. When the message alphabet size $q$ is a prime number, and there are $r$ messages for each active user, such that the bundled message has an alphabet of size $q^r \geq n$, we can adopt the Bush construction \cite{bush1952orthogonal} to construct a special covering array, in which each pattern is covered by exactly one of its rows. Such a covering array is an orthogonal array of index unity.

In applications, the regime of $q^r \geq n$ can be relevant. Consider the example of $q = 2$: if the bundled message is two bytes (i.e., $r = 16$) then $q^r = 2^{16} = 65536$, and three bytes correspond to $q^r = 2^{24} = 1677216$.

\subsubsection{Construction}

Let $Q = q^r \geq n$ be a prime power, and let $\mathbb{F}_Q$ denote the finite field of order $Q$.

\paragraph{Step 1 (User labeling)}
Assign to each user $i \in \{1, \ldots, n\}$ a distinct field element $x_i \in \mathbb{F}_Q$. This is possible because $|\mathbb{F}_Q| = q^r \geq n$.

\paragraph{Step 2 (Polynomial enumeration)}
Let $\mathcal{F}$ be the set of all polynomials over $\mathbb{F}_Q$ of degree strictly less than $k$:
\[
\mathcal{F} = \left\{ f(x) = c_{k-1} x^{k-1} + c_{k-2} x^{k-2} + \cdots + c_0 : c_j \in \mathbb{F}_Q \right\}.
\]
There are exactly $|\mathcal{F}| = Q^k$ such polynomials, each uniquely identified by its coefficient vector $(c_{k-1}, \ldots, c_0) \in \mathbb{F}_Q^k$.

\paragraph{Step 3 (Array formation)}
For each polynomial $f \in \mathcal{F}$, Evaluate its values over $(x_1, \ldots, x_n)$:
\[
E_f = \big( f(x_1), f(x_2), \ldots, f(x_n) \big) \in \mathbb{F}_Q^n.
\]
The resulting $Q^k \times n$ array $\mathcal{C} = \{ E_f : f \in \mathcal{F} \}$ is the covering array used in the DMRA coding scheme. Note that the row index can be represented by the coefficient vector $(c_{k-1}, \ldots, c_0)$ of $f$.

\subsubsection{Covering Property}

We verify that $\mathcal{C}$ is a covering array $\mathrm{CA}(Q^k; n, k, Q)$, and that in fact it is an orthogonal array of index unity $\mathrm{OA}(Q^k; n, k, Q, 1)$. Take an arbitrary pattern $(\underline{s}, \underline{w}) \in \mathcal{P}$ corresponding to $k$ active users $\mathcal{A} = \{i_1, \ldots, i_k\} \subseteq \{1, \ldots, n\}$ and their messages $\{w_i : i \in \mathcal{A}\} \subset \mathbb{F}_Q^k$. The pattern is covered by a row $E_f \in \mathcal{C}$ if and only if
\[
f(x_i) = w_i \quad \forall i \in \mathcal{A}.
\]
The following well-known result guarantees that exactly one such polynomial exists.

\begin{lemma} \label{lem:interpolation}
Let $\mathcal{A}$ be an arbitrary set of $k$ distinct user indices, and let $\{w_i : i \in \mathcal{A}\} \subset \mathbb{F}_Q^k$ be arbitrary. There exists exactly one polynomial $f \in \mathcal{F}$ such that $f(x_i) = w_i$ for all $i \in \mathcal{A}$.
\end{lemma}

\begin{proof}
For existence, Lagrange's interpolation formula gives
\begin{equation}\label{eqn:lagrange}
f(x) = \sum_{i \in \mathcal{A}} w_i \prod_{\substack{t \in \mathcal{A} \\ t \neq i}} \frac{x - x_t}{x_i - x_t},
\end{equation}
which is well-defined since all $\{x_i: i \in \mathcal{A}\}$ are distinct by user labeling in the construction of $\mathcal{C}$. The degree of $f$ is at most $k-1$. For uniqueness, suppose $f$ and $g$ both satisfy the $k$ interpolation conditions. Then $h = f - g$ has degree strictly less than $k$ and has $k$ distinct roots $\{x_i: i \in \mathcal{A}\}$. The only polynomial satisfying these properties is the zero polynomial; hence $h \equiv 0$, so $f = g$.
\end{proof}

By Lemma~\ref{lem:interpolation}, every pattern is covered by one and only one row in $\mathcal{C}$, and therefore $\mathcal{C}$ is an orthogonal array of index unity.

\subsubsection{Encoding and Decoding}

The covering codebook defines the first-stage encoding map $g: \mathcal{P} \mapsto \{1, \ldots, Q^k\}$ as follows. Given a pattern $(\underline{s}, \underline{w})$, the encoder finds the unique interpolating polynomial $f \in \mathcal{F}$ via Lagrange's interpolation formula (\ref{eqn:lagrange}) and outputs its coefficient vector so as to identify the row index $g(\underline{s}, \underline{w})$, which then undergoes the second stage of the encoding procedure to produce the binary codeword $c(\underline{s}, \underline{w})$.

An active user $i$ receives the coefficient vector, recovers the corresponding polynomial $f$, and evaluates it at its own field element $x_i$ to obtain its message:
\[
w_i = f(x_i).
\]

\subsubsection{Optimality}

We now show that the coding scheme achieves zero overhead. Since $\mathcal{C}$ is an orthogonal array of index unity, each row covers exactly $\binom{n}{k}$ patterns, and each row occurs as $g(\underline{S}, \underline{W})$ with probability $Q^{-k}$. That is, $g(\underline{S}, \underline{W})$ is a uniform random variable over $\{1, \ldots, Q^k\}$. In comparison, conditioned upon $\underline{S}$, the messages $\underline{W}$ also obeys the uniform distribution over an alphabet of size $Q^k$. Therefore, encoding $g(\underline{S}, \underline{W})$ is probabilistically equivalent to encoding $\underline{W}$ conditioned upon $\underline{S}$, and hence also achieves the expected codeword length $\bar{\ell}_{\underline{W}|\underline{S}}$, thereby achieving zero overhead. So we have the following theorem.

\begin{theorem} \label{thm:primepower}
Let $Q = q^r \geq n$ be a prime power. The DMRA coding scheme based on the orthogonal array of index unity $\mathrm{OA}(Q^k; n, k, Q, 1)$ achieves zero overhead.
\end{theorem}

\subsection{Extension to Arbitrary Alphabet Sizes}

Via a mixed-radix representation, we can extend the DMRA coding scheme to the general case where the alphabet size $q$ is not prime. Let $q = \prod_{j=1}^m q_j$ be the prime-power factorization of the alphabet size. So each $w \in \{0, \ldots, q - 1\}$ admits a unique mixed-radix representation as
\[
w = a_1 \prod_{j=2}^m q_j + a_2 \prod_{j=3}^m q_j + \cdots + a_{m-1} q_m + a_m,
\]
where $a_j \in \{0, \ldots, q_j - 1\}$.

Choose the bundling factor
\[
r = \max_{1 \leq j \leq m} \left\lceil \log_{q_j} n \right\rceil,
\]
and set $Q_j = q_j^r$. Each $Q_j$ is a prime power and satisfies $Q_j \geq n$. Consider the $r$ messages bundled together $\{w^{(1)}, \ldots, w^{(r)}\}$, and denote the mixed-radix representation of $w^{(l)}$ as
\[
w^{(l)} = a_1^{(l)} \prod_{j=2}^m q_j + a_2^{(l)} \prod_{j=3}^m q_j + \cdots + a_{m-1}^{(l)} q_m + a_m^{(l)},
\]
for $l \in \{1, \ldots, r\}$. So the messages $\{w^{(1)}, \ldots, w^{(r)}\}$ can be equivalently represented by $\{\mathbf{A}_1, \ldots, \mathbf{A}_m\}$ where $\mathbf{A}_j = (a_j^{(1)}, \ldots, a_j^{(r)})$, for $j \in \{1, \ldots, m\}$. We can further map each $\mathbf{A}_j$ to a field element $\tilde{w}_j \in \mathbb{F}_{Q_j}$ via the base-$q_j$ expansion as
\[
\tilde{w}_j = \sum_{l=1}^r a_j^{(l)} q_j^{l-1}.
\]
This way, the messages $\{w^{(1)}, \ldots, w^{(r)}\}$ are converted to $m$ field elements $\{\tilde{w}_1, \ldots, \tilde{w}_m\}$, each over its corresponding finite field. For $n$ users, the messages are then collectively denoted as $\{\underline{\tilde{w}}_1, \ldots, \underline{\tilde{w}}_m\}$.

Now, for each $j \in \{1, \ldots, m\}$, we can encode $(\underline{s}, \underline{\tilde{w}}_j)$ using the coding scheme in the previous subsection. For active users, the encoder finds the unique polynomial $f_j$ over $\mathbb{F}_{Q_j}$ of degree strictly less than $k$ satisfying
\[
f_j(x_i) = \tilde{w}_{j,i},
\]
for each active user $i$, where $x_i \in \mathbb{F}_{Q_j}$ is the label assigned to user $i$. According to the analysis in the previous subsection, Theorem \ref{thm:primepower} holds for each component message $\tilde{w}_j$, for $j \in \{1, \ldots, m\}$, and hence the overall overhead also vanishes:
\begin{corollary} \label{cor:arbitrary}
For any $(n, k, q)$, via message bundling, the DMRA coding scheme based on applying the orthogonal array of index unity to component messages yielded by mixed-radix representation achieves zero overhead.
\end{corollary}

\begin{example}
Consider $(n, k, q) = (4, 2, 6)$. Factor $q = 2 \cdot 3$, and choose $r = 2$, yielding $Q_1 = 4$ and $Q_2 = 9$. Suppose users 1 and 3 are active with bundled messages $\mathbf{w}_1 = (2, 3)$ and $\mathbf{w}_3 = (0, 5)$. The mixed-radix representation gives:
\begin{itemize}
\item User 1: $2 \mapsto (0, 2)$, $3 \mapsto (1, 0)$ $\Rightarrow$ $\mathbf{A}_1^{(1)} = (0, 1)$, $\mathbf{A}_2^{(1)} = (2, 0)$.
\item User 3: $0 \mapsto (0, 0)$, $5 \mapsto (1, 2)$ $\Rightarrow$ $\mathbf{A}_1^{(3)} = (0, 1)$, $\mathbf{A}_2^{(3)} = (0, 2)$.
\end{itemize}
The encoder interpolates two polynomials over $\mathbb{F}_4$ and $\mathbb{F}_9$, respectively. Each active user evaluates both polynomials at its own labeling field element and recovers its original message block.
\end{example}

\subsection{A Connection with Reed-Solomon Codes}

The algebraic construction in this section admits a coding-theoretic interpretation. The array $\mathcal{C}$ is precisely the set of all codewords of a Reed-Solomon code of dimension $k$ and length $n$ over $\mathbb{F}_Q$. DMRA encoding, i.e., finding the unique polynomial through $k$ specified evaluations, is exactly the erasure-decoding procedure for this Reed-Solomon code; while DMRA decoding, i.e., evaluating the polynomial at a user's labeling field element, is exactly the encoding procedure.

\section{Complexity Analysis}\label{sec:complexity}

We now analyze the complexity of implementing the two DMRA coding schemes developed in the previous two sections. The analysis covers two aspects: the construction and storage of codebooks, and encoding and decoding of messages. A summary of the comparison between the two DMRA coding schemes is provided in Table~\ref{tab:comparison}.

\subsection{Codebook Construction and Storage}

The two schemes differ substantially in both the time required to construct the codebook and the space required to store it.

For the greedy scheme, the codebook is a covering array constructed greedily row by row. Even if we use the density algorithm (see \cite{bryce07density}, \cite{bryce09density}) rather than searching exhaustively over all possible rows, the complexity is still substantial. According to \cite{bryce09density}, the complexity of generating one row is
\[
O\left(nq^k\binom{n-1}{k-1}\right).
\]
Combining this with the bound \(M=O(kq^k\log n)\) on the number of rows, the overall construction complexity is
\[
O\left(kq^{2k}n\binom{n-1}{k-1}\log n\right).
\]
For fixed \(k\) and \(q\), this becomes \(O(n^{k+1}\log n)\). This construction is performed offline, and the resulting covering array can be reused for successive messages throughout the transmission. In addition, the construction of the Huffman code incurs \(O(M)\) operations, which is \(O(\log n)\) for fixed \(k\) and \(q\).

The constructed covering array must also be stored explicitly at both the base station and all users. Since it contains \(Mn\) entries over a \(q\)-ary alphabet, its storage requirement is \(O(n\log n)\) bits for fixed \(k\) and \(q\). Besides this, a Huffman code table is needed, with \(M = O(\log n)\) entries.

For the algebraic scheme, no explicit codebook construction or storage is required. The codebook is defined implicitly by the finite field parameters, the public user labeling rule, and polynomial evaluation. The required polynomials are determined from the messages through interpolation at the encoder and can be evaluated on demand at the decoder. Thus, there is no separate offline codebook construction cost.

The finite field representation requires a small amount of public parameter storage. In particular, specifying an extension field \(\mathbb{F}_{q^r}\) in polynomial-basis representation requires an irreducible polynomial of degree \(r\), which takes \(O(r\log q)\) bits. Each user also needs its own field-element label, requiring \(\lceil\log_2 n\rceil\) bits. Hence, for fixed \(q\) and \(r = O(\log n)\), the persistent storage requirement is \(O(\log n)\) bits per user. Note that this is parameter storage rather than explicit codebook storage: no rows of the orthogonal array need to be actually realized beforehand. Finally, a Huffman code table for a uniform source over $\{1, \ldots, q^k\}$ is needed for compressing the index of the polynomial.

\subsection{Message Encoding and Decoding}

For the greedy scheme, encoding requires a sequential search through the covering array until the first matching row is found. Checking a row costs \(O(k)\) symbol operations. Since the expected index of the first matching row satisfies \(\mathbb{E}[g(S,W)]\le q^k\), the average-case encoding complexity is \(O(kq^k)\) symbol operations per message. In the worst case, all \(M=O(kq^k\log n)\) rows may be examined, giving \(O(k^2q^k\log n)\) symbol operations. Decoding requires each active user to read one entry of the selected row, and hence costs \(O(1)\) operations per user per message.

For the algebraic scheme, encoding and decoding are performed through polynomial interpolation and evaluation, respectively. For a prime-power alphabet size \(q\), interpolation requires \(O(k^2)\) field operations, while evaluation at each active user's field element requires \(O(k)\) field operations. For a general alphabet size, the mixed-radix construction applies these operations over \(m\) component fields, giving \(O(mk^2)\) and \(O(mk)\) field operations, respectively. Note that these operation counts are independent of \(n\).

With message extension, \(r=\lceil\log_q n\rceil\) and each field operation corresponds to multiple bit-level operations. Under a polynomial-basis representation, the corresponding bit-level complexities are thus \(O(k^2 r \log q) = O(k^2\log n)\) for encoding and \(O(k r \log q) = O(k\log n)\) for decoding, for fixed prime-power $q$. The logarithmic dependence on \(n\) arises from finite field arithmetic rather than from the number of interpolation constraints.

\begin{table*}[htbp]
\centering
\caption{Comparison of greedy and algebraic DMRA coding schemes.}
\label{tab:comparison}
\renewcommand{\arraystretch}{1.5}
\begin{threeparttable}
\begin{tabular}{|c|c|c|}
\hline
\textbf{Aspect} & \textbf{Greedy Scheme} & \textbf{Algebraic Scheme} \\
\hline
Codebook
& Covering array
& Orthogonal array of index unity\\

\hline
Encoding
& \makecell[c]{Average $O(kq^k)$ \\
Worst-case $O(k^2q^k\log n)$ }
& $O(mk^2)$  \\

\hline
Decoding (per user)
& $O(1)$ 
& $O(mk)$  \\

\hline
Coding overhead
& $< 1 + \log_2 e$
& Zero\\

\hline
Codebook storage
& Explicit ($O(n \log n)$ entries)
& Implicit \\

\hline
Coding granularity
& Symbol-wise
& Bundles of $r$ messages \\
\hline
\end{tabular}
\begin{tablenotes}
\footnotesize
\item Notes: The complexities are measured in symbol operations for the greedy
scheme and field operations for the algebraic scheme. Here, $m=1$ for prime-power $q$, while $m$ is the number of distinct prime factors of $q$ in the mixed-radix construction. The algebraic scheme uses a common
block length $r=\max_j\lceil\log_{q_j}n\rceil$.
\end{tablenotes}
\end{threeparttable}
\end{table*}

\section{Conclusion}\label{sec:conclusion}

We have studied a coding problem arising in downlink massive random access through the framework of covering arrays. A deterministic greedy construction establishes a universal overhead bound of less than $1+\log_2 e$ bits, independent of the number of potential users. Furthermore, an algebraic construction based on orthogonal arrays of index unity achieves zero coding overhead, attaining the information-theoretic lower bound. The latter construction exploits polynomial interpolation and evaluation over extended finite fields, admits an implicit codebook representation, and has a natural connection to Reed–Solomon codes. Together, these two constructions provide complementary approaches to DMRA coding: the greedy scheme offers a bounded-overhead solution for arbitrary parameters, while the algebraic scheme achieves optimal coding efficiency at the cost of message extension. An interesting direction for future work, therefore, is to investigate whether zero overhead and efficient coding can be achieved without message extension. This would be particularly relevant for certain mission-critical tasks where short messages must be transmitted with minimal delay.

\section*{Use of AI}

ChatGPT was used to improve the language and readability of the manuscript. No scientific content was generated by the AI system.

\bibliographystyle{IEEEtran}
\bibliography{reference}

\vfill

\end{document}